\documentclass[conference]{IEEEtran}
\IEEEoverridecommandlockouts

\usepackage{cite}
\usepackage{amsmath,amssymb,amsfonts}
\usepackage{algorithmic}
\usepackage{graphicx}
\usepackage{textcomp}
\usepackage{xcolor}
\usepackage{float}
\usepackage{comment}
\usepackage{multirow}
\usepackage{array}
\usepackage{graphicx}

\usepackage{booktabs}
\usepackage{todonotes}

\def\BibTeX{{\rm B\kern-.05em{\sc i\kern-.025em b}\kern-.08em
    T\kern-.1667em\lower.7ex\hbox{E}\kern-.125emX}}
\begin{document}

\title{TriSpark: A Sparse Ternary Spiking Transformer with Event-Driven Acceleration on Edge FPGAs%
\thanks{This work is supported in part by the Outstanding Young Scholars Program of the Scientific Research Projects of the Education Department of Hunan Province (25B0813).Corresponding author: cym18237017350@outlook.com.}
}

\author{%
\begin{tabular}{@{}c@{\hspace{0.02\textwidth}}c@{\hspace{0.02\textwidth}}c@{}}

\begin{tabular}{ccc}
\parbox[t]{0.30\textwidth}{\centering\vspace{0pt}
{\normalsize 1\textsuperscript{st} Jun Yang}\\[0.2em]
{\footnotesize\textit{School of Computer Science and Engineering}}\\
{\footnotesize\textit{Changsha University}}\\
{\footnotesize Changsha, China}
}
&
\parbox[t]{0.30\textwidth}{\centering\vspace{0pt}
{\normalsize 2\textsuperscript{nd} Yingxuan Xiao}\\[0.2em]
{\footnotesize\textit{School of Computer Science and Engineering}}\\
{\footnotesize\textit{Changsha University}}\\
{\footnotesize Changsha, China}
}
&
\parbox[t]{0.30\textwidth}{\centering\vspace{0pt}
{\normalsize 3\textsuperscript{rd} Feiyang Li}\\[0.2em]
{\footnotesize\textit{School of Computer Science and Engineering}}\\
{\footnotesize\textit{Changsha University}}\\
{\footnotesize Changsha, China}
}

\\[0.8em]

\parbox[t]{0.30\textwidth}{\centering\vspace{0pt}
{\normalsize 4\textsuperscript{th} Tingyang Zou}\\[0.2em]
{\footnotesize\textit{School of Computer Science and Engineering}}\\
{\footnotesize\textit{Changsha University}}\\
{\footnotesize Changsha, China}
}
&
\parbox[t]{0.30\textwidth}{\centering\vspace{0pt}
{\normalsize 5\textsuperscript{th} Yumeng Cao$^\ast$}\\[0.2em]
{\footnotesize\textit{School of Computer Science and Engineering}}\\
{\footnotesize\textit{Changsha University}}\\
{\footnotesize Changsha, China}
}

&
\parbox[t]{0.30\textwidth}{\centering\vspace{0pt}
{\normalsize 6\textsuperscript{th} Changhong Li}\\[0.2em]
{\footnotesize\textit{Electronics and Electrical Engineering}}\\
{\footnotesize\textit{Trinity College Dublin}}\\
{\footnotesize Dublin, Ireland}
}

\end{tabular}

\end{tabular}%
}
\maketitle


\begin{abstract}

Spiking Transformers have shown strong potential for
image classification, but their deployment on
resource-constrained edge devices remains difficult due to the limited representation capability of binary spikes and the high computational cost of attention and projection layers.
In this work, we present TriSpark, a sparse ternary Spiking Transformer framework for FPGA edge platforms.
TriSpark introduces ternary spikes into the Q/K/V branches to preserve positive and negative responses, while block-wise learnable scaling is employed to adjust the magnitude of attention outputs.
RIA-guided 8:16 semi-structured weight pruning is further applied to the Q/K/V and MLP projection layers to reduce redundant computation and storage overhead while retaining important weights and preserving classification accuracy.
TriSpark adopts an ExSpike-inspired event-driven architecture with nonzero event detection, 8:16 sparsity, and an attention core supporting positive and negative spike computation to translate spike and weight sparsity into practical hardware acceleration.
Experimental evaluation demonstrates that
TriSpark preserves classification accuracy while turning spike and weight sparsity into measured speed and energy gains. 
On a PYNQ-Z2 FPGA, TriSpark reaches an area-normalised energy efficiency of 10.32 GOPS/W/kLUTs, which is 1.46$\times$ and 2.8$\times$ higher than ExSpike and FireFly-T, and RIA 8:16 lowers its energy per image by 25\% over dense weights.
\end{abstract}

\section{Introduction}
Spiking Neural Networks (SNNs) have attracted increasing attention in recent years due to their event-driven computation and potential for low-power operation~\cite{b25}.
Spiking Transformers combine spiking neurons with self-attention mechanisms~\cite{b2,b26}, enhancing feature
representation while exploiting spike sparsity.
SpikingFormer~\cite{b1} introduces spike-driven residual learning to reduce non-spiking operations, providing a foundation for efficient Spiking Transformer design.
However, complex network architectures also incur substantial computational and memory overhead.
Reducing hardware resource consumption and improving inference efficiency on resource-constrained edge FPGAs remain important challenges~\cite{b6,b11}.


Existing Spiking Transformers predominantly employ binary spikes in $\{0,1\}$, limiting their ability to represent negative neuronal responses.
Ternary spikes in $\{-1,0,+1\}$ distinguish positive and negative responses~\cite{b3},
allowing self-attention to preserve interactions between features of different polarities.
However, directly replacing binary spikes with ternary spikes changes the numerical
distribution of attention outputs and introduces additional hardware overhead for signed computation.

Meanwhile, the Attention and MLP layers still contain redundant weights, resulting in additional computational and storage requirements.
Semi-structured pruning can reduce weight redundancy~\cite{b5}, but achieving actual FPGA acceleration requires skipping ineffective operations associated with zero-valued weights~\cite{b7,b8}.
Event-driven architectures improve computational efficiency by exploiting sparse spike activity~\cite{b18,b23}.
ExSpike~\cite{b4} reduces redundant computation through event-driven processing and event compression, but its original binary Attention does not support signed interactions between ternary spikes.
Efficiently integrating ternary Attention computation and sparse weight processing while avoiding redundant operations on FPGA remains a challenge.


To address these challenges, we present TriSpark, a sparse ternary Spiking Transformer based on SpikingFormer.
Ternary spiking neurons are introduced into the Q/K/V branches to preserve positive and negative spike polarities, while block-wise learnable scaling is employed to adjust
the magnitude of attention outputs.
Furthermore, RIA-guided 8:16 semi-structured pruning is applied to reduce redundant weights in the Attention projection and MLP layers.
TriSpark accelerators are implemented on a PYNQ-Z2 FPGA to verify the proposed ternary Attention and sparse matrix computation. The main contributions of this paper are summarised as follows.



\begin{itemize}
\item 
We replace binary spikes in the Q/K/V branches of SSA with ternary spikes to reduce information loss and improve model accuracy.


 \item We integrate N: M sparsity into the attention and projection layers within a hardware-software co-design manner to incorporate event sparsity and improve bandwidth efficiency and real-time performance of the accelerator.



\item We evaluate the performance of the CNN and Transformer accelerators designed with TriSpark on PYNQ-Z2, demonstrating up to 2.8$\times$ area-normalised energy efficiency compared with previous works.

\end{itemize}

The remainder of this paper is organised as follows.
Section~\ref{sec:related_work} describes related work on Spiking Transformers, sparse computation, and FPGA acceleration.
Section~\ref{sec:proposed_method} describes the proposed ternary attention, learnable scaling mechanism, RIA-guided weight pruning, and FPGA hardware implementation.
Section~\ref{sec:experimental_results} evaluates the performance of the proposed accelerators.
Finally, Section~\ref{sec:conclusion} concludes the paper.

\section{Related Work}\label{sec:related_work}

\subsection{Spiking Transformers and Event-Driven Acceleration}
Spiking Transformers combine self-attention~\cite{b2}
with event-driven computation, while SpikingFormer~\cite{b1}
employs spike-driven residual learning to reduce
non-spiking operations.
However, conventional binary spikes cannot represent both polarities, whereas BSA~\cite{b3} uses ternary spikes to preserve signed interactions. ExSpike~\cite{b4} reduces redundant computation and memory accesses through event-driven execution and adjacent-position event compression (APEC).



Although studies demonstrate the potential of ternary representations and event-driven computation, but integrating signed spikes with semi-structured sparsity and mapping them efficiently onto resource-constrained FPGAs requires further investigation.
FPGA SNN accelerators such as Cerebron~\cite{b18}, DeepFire2~\cite{b19}, NEURAL~\cite{b21}, STISA~\cite{b22} and SConvNSys~\cite{b24} target convolutional SNNs, while SpikeTA~\cite{b20} and FireFly-T~\cite{b23} accelerate spiking Transformers with DSP-heavy datapaths.
However, none of them targets ternary CNN or transformer accelerators.

\subsection{Semi-Structured Weight Sparsity and Hardware-Aware Optimisation}
FINN \cite{b10} is a streaming dataflow accelerator framework designed for low-precision neural networks.Weight pruning reduces redundant parameters, but unstructured sparsity often introduces indexing and memory access overhead. N:M semi-structured pruning retains a fixed number of weights within each group, producing a more regular sparsity pattern that is better suited to hardware implementation.
The RIA pruning method \cite{b5} combines relative weight importance with input activation information for post-training pruning. Pruning acceleration for embedded FPGAs \cite{b7} uses zero-skipping to reduce unnecessary computations. FAS-Trans \cite{b8} optimises Transformer computation by exploiting sparsity in attention and MLP layers, while SiST \cite{b9} reduces redundant operations through token similarity and sparsity prediction. AccelTran \cite{b13} is a sparsity-aware accelerator that skips computation dynamically during Transformer inference.However, it targets general Transformers rather than spike-based models.Energy-aware computing has also been explored through IECL~\cite{zhou2022iecl}, ECMS~\cite{zhou2022ecms}, and reinforcement-learning-based edge server placement~\cite{zhou2025rl} and deployment~\cite{zhou2026rl}, and privacy-preserving federated learning~\cite{zhou2026p}.

\subsection{FPGA-Based Edge SNN and Position of This Work}

The reconfigurable datapaths and flexible precision of FPGAs make them suitable for resource-constrained edge inference. FlexViT~\cite{b11} developed a reconfigurable accelerator for edge vision Transformers.

Transformer inference optimisation on PYNQ-Z2 has been investigated for real-time anomaly detection \cite{b12}, while a BRAM-banked, double-buffered matrix multiplication accelerator \cite{b16} has been developed for Transformer inference on edge FPGAs.
These studies indicate the importance of co-designing model computation and hardware dataflows for efficient FPGA inference. ESL-former~\cite{b17} combines event-sparse linear attention with FPGA acceleration for malware detection, demonstrating the potential of hardware-supported event sparsity. Building on SpikingFormer, this work introduces ternary Q/K/V spikes, learnable attention scaling and RIA-guided 8:16 semi-structured weight pruning. Using ExSpike as an event-driven hardware reference, this work investigates the co-optimisation of weight-level and spike-level sparsity on resource-constrained FPGAs.


\section{Methodology}\label{sec:proposed_method}


TriSpark is built upon SpikingFormer and consists of a spiking tokeniser, Spiking Transformer blocks, and a classification head.Each block comprises Spiking Self-Attention (SSA) and a multilayer perceptron (MLP), with residual connections between blocks.The framework focuses on ternary spikes, learnable attention scaling, and RIA-guided semi-structured weight pruning.


\begin{figure}[t!]
    \centering
    \includegraphics[width=0.5\textwidth]{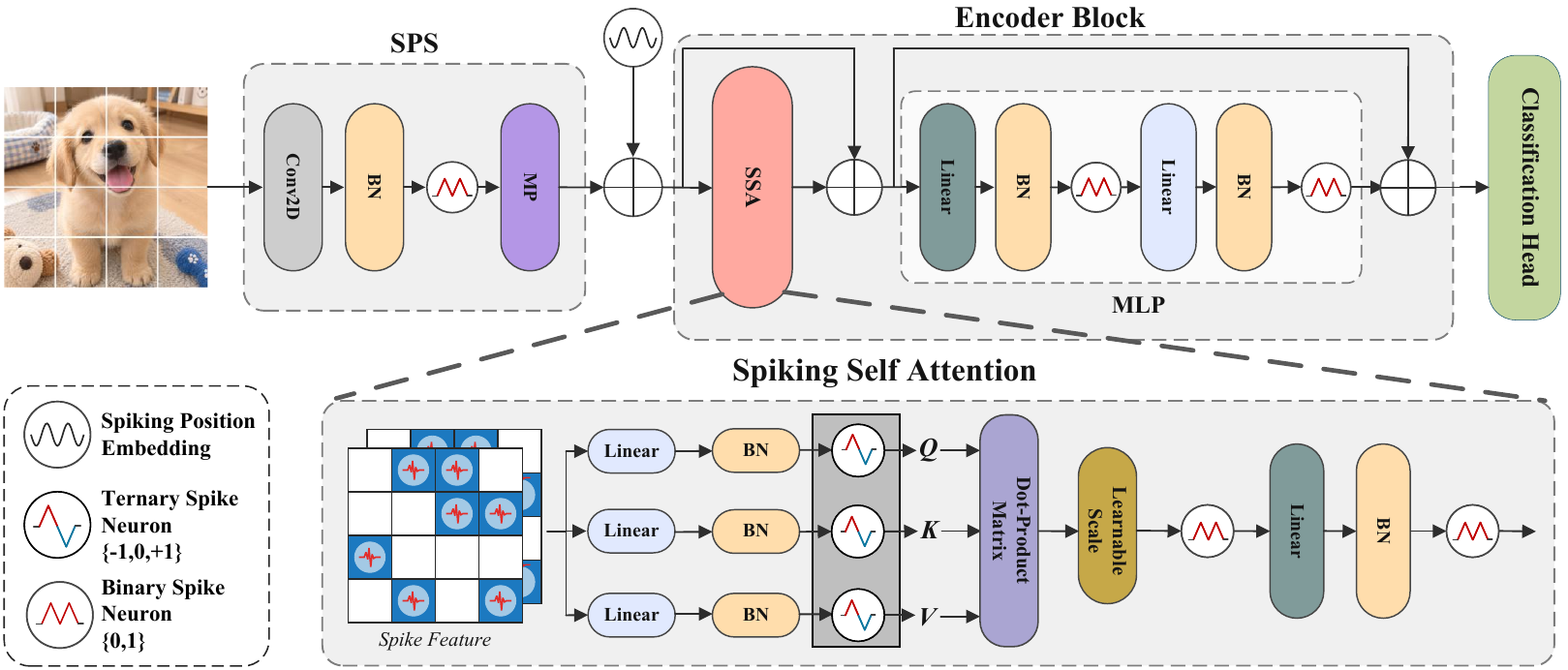} 
    \caption{Overall architecture and internal computation flow of the SSA module.}
    \label{fig1}
\end{figure}

As illustrated in Fig.~\ref{fig1}, Binary spikes in the Q/K/V branches are converted into ternary spikes, with +1 emitted when the membrane potential exceeds the positive threshold, -1 when it falls below the negative threshold, and 0 otherwise, preserving negative information lost through binarisation.


Since ternary spikes can alter attention output magnitudes, a learnable scaling coefficient is introduced to adapt each Transformer block's attention response.Subsequently, RIA-guided post-training pruning is applied to Q/K/V and MLP projection weights using 8:16 semi-structured sparsity.Spike representation and weight connections address two sources of redundancy. On the hardware side, ExSpike serves as the event-driven reference, while ternary spike computation and semi-structured weight sparsity are implemented on PYNQ-Z2.
In the following sections, we will introduce the implementation effectiveness of the learnable scaling factor in the ternary spiking Transformer model, as well as the FPGA-oriented sparse architecture implementation.




\subsection{Ternary Spikes and Attention with Learnable Scaling}

In traditional Transformers, Q and K use real-valued vectors to compute token correlations through matrix multiplication, while V aggregates features. However, to reduce computational complexity, SpikingFormer uses binary Q/K/V spikes in Spiking Self-Attention (SSA), restricted to $\{0,1\}$~\cite{b1}.

\begin{figure}[t!]
    \centering
    \includegraphics[width=0.5\textwidth]{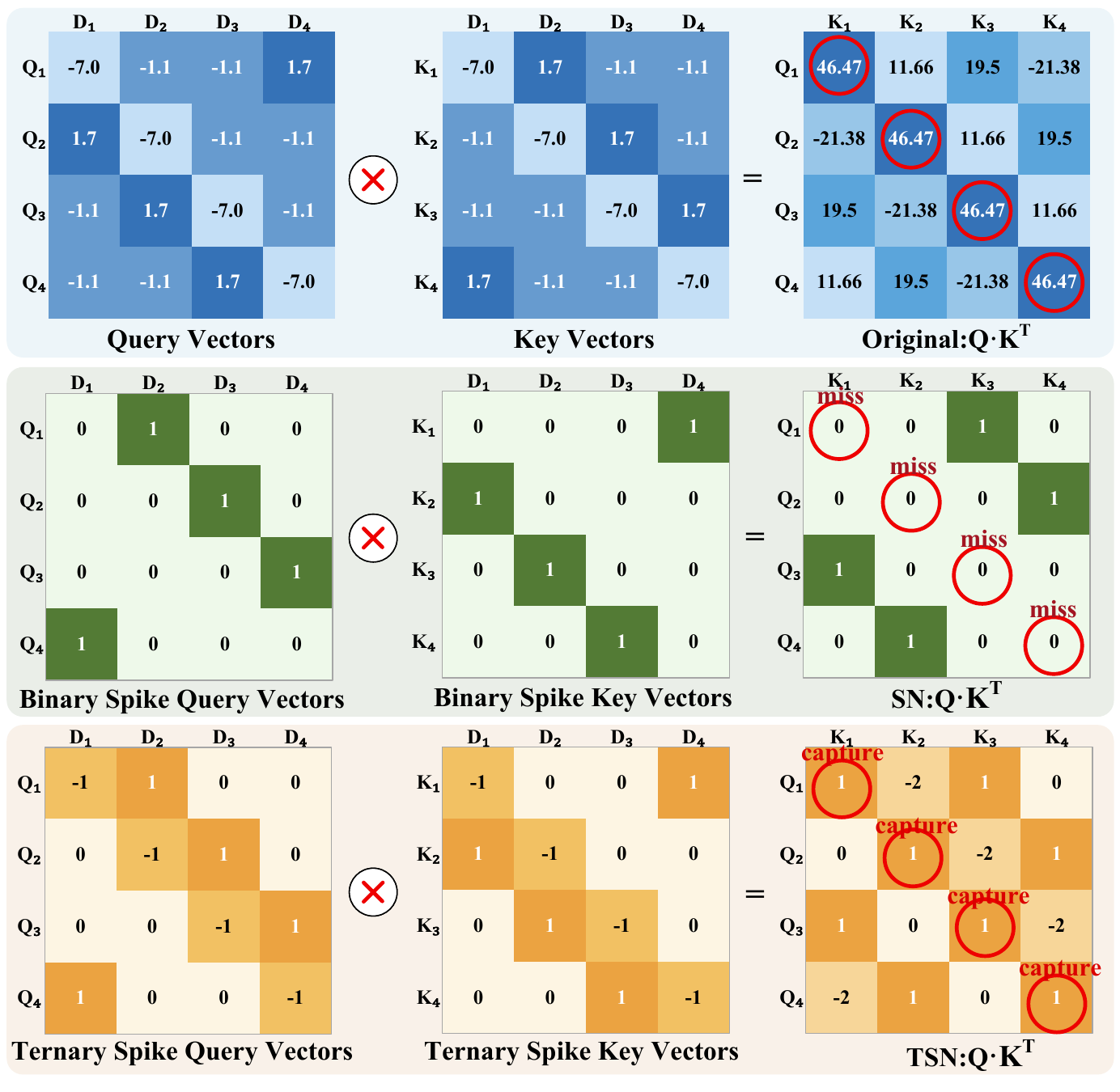} 
    \caption{Computational comparison between binary and ternary spikes.}
    \label{fig2}
\end{figure}

As shown in Fig.~\ref{fig2}, binary threshold-based firing maps both positive and negative responses below the firing threshold to zero, causing the loss of important feature correlations in the resulting matrix.
In contrast, ternary spikes $\{-1,0,+1\}$ preserve negative-polarity information lost during binarisation, thereby better preserving the numerical distribution of the original matrix product and enhancing the feature representation capability of the attention module.

These neurons follow the membrane potential update, spike generation, and reset processes of the leaky integrate-and-fire (LIF) model, defined as follows:
\begin{equation}
U[t+1] = H[t]+\frac{1}{\tau}\left(X[t+1]-H[t]\right)
\end{equation}
\begin{equation}
S[t+1] = \operatorname{Sign}(U[t+1])  \Theta\left(|U[t+1]|-V_{\mathrm{th}}\right)
\end{equation}
\begin{equation}
H[t+1] = U[t+1]-S[t+1]V_{\mathrm{th}}
\end{equation}

where\(U[t+1]\) denotes the membrane potential before spike generation at the current time step, \(H[t]\) is the membrane potential after reset at the previous time step, \(X[t+1]\) represents the current input current, \(\tau\) is the time constant, and \(V_{\mathrm{th}}\) is the firing threshold. The neuron generates ternary spikes according to the polarity of the membrane potential and its magnitude relative to the threshold,
and the membrane potential is subtractively reset upon spike generation.

The spike outputs of the Q/K/V branches are converted to ternary representations, while the remaining spiking layers retain their binary representations. Given an input feature \(X_t\), the outputs of the three projection branches are defined as follows:
\begin{equation}
Z_t=\mathcal{T}\left(\operatorname{BN}(W_ZX_t)\right),
\quad Z\in\{Q,K,V\},
\end{equation}
where \(W_Q\), \(W_K\), and \(W_V\) denote the learnable projection weights, and \(\mathcal{T}(\cdot)\) represents the ternary spiking neuron. Ternary spikes distinguish positive, negative, and zero responses, allowing attention computation to preserve interactions between different polarities. These interactions may alter the magnitude distribution of attention outputs. To accommodate the feature responses of different Transformer blocks, we introduce a learnable scaling coefficient. The attention computation of the \(l\)-th block is defined as follows:
\begin{equation}
A_l=s_l(Q_lK_l^\top)V_l
\end{equation}
\begin{equation}
Y_l=\mathrm{SN}(A_l),
\end{equation}
where \(s_l\) is the learnable scaling coefficient of the \(l\)-th block, and \(\mathrm{SN}(\cdot)\) denotes the subsequent spiking neuron operation.
Under the Global Scaling configuration, each Transformer block learns a single scaling coefficient shared across all attention heads within that block.
This coefficient is optimised during training to adjust the magnitude of the attention output according to the feature responses of each block, introducing only a small number of additional parameters.

\begin{figure}[t!]
    \centering
    \includegraphics[width=0.5\textwidth]{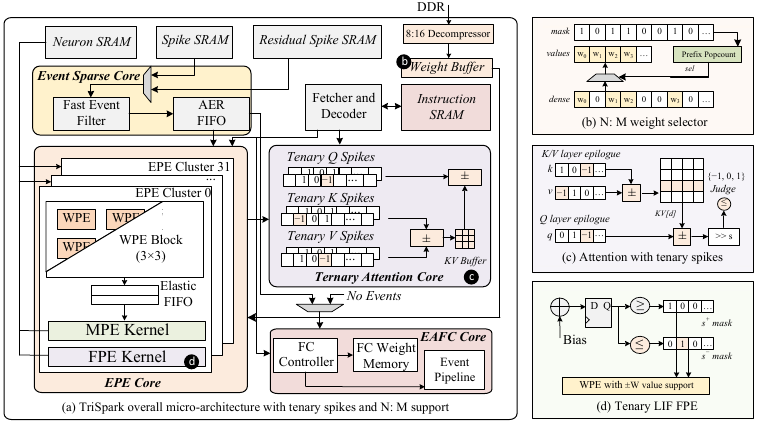} 
    \caption{Micro-architecture of the proposed TriSpark accelerator with ternary spikes and N: M sparsity support.}
    \label{fig3}
\end{figure}

\subsection{RIA-Guided Semi-Structured Weight Pruning}


To reduce weight redundancy, TriSpark uses RIA scoring for post-training 8:16 semi-structured pruning of Transformer projection layers~\cite{b5}.Conventional magnitude pruning considers only the weight magnitudes, whereas RIA also accounts for the relative importance within rows and columns and for the input activations.
The relative importance of weight \(W_{ij}\) is defined as:
\begin{equation}
\mathrm{RI}_{ij}
=
\frac{|W_{ij}|}{\sum_{i'}|W_{i'j}|}
+
\frac{|W_{ij}|}{\sum_{j'}|W_{ij'}|},
\end{equation}
where \(W_{ij}\) denotes the connection weight from the \(j\)-th input channel to the \(i\)-th output channel. The two denominators represent the sums of the absolute weight values in the corresponding column and row, respectively. This score measures the relative importance of \(W_{ij}\) within its corresponding row and column. RIA further incorporates input activation information to obtain the importance score:
\begin{equation}
\mathrm{RIA}_{ij}
=
\mathrm{RI}_{ij}
\times
(\|X_j\|_2)^a.
\end{equation}
where \(X_j\) denotes the activation of the \(j\)-th input channel, and \(a\) controls the influence of activation information and is set to 0.5 in this work. The input activation strength is estimated using an exponential moving average (EMA) of the mean squared activations, so the weight score accounts for both relative weight importance and input responses.

With the RIA scores, weights are divided into groups of 16 along the input-channel dimension, with the eight highest-scoring weights retained in each group to form an 8:16 semi-structured sparsity pattern. RIA-guided 8:16 pruning is applied to the Q/K/V and MLP projection layers across four Transformer blocks (20 layers in total), achieving 50\% sparsity in the target layers.
For the model deployed in our case studies, the masks are further refined during training.
The pruned weights are quantised to INT8 and packed with validity masks for compressed storage to reduce off-chip memory access overhead on the FPGAs.

\subsection{FPGA-Oriented Sparse Execution}


{To support ternary spikes and RIA 8:16 weight sparsity in hardware, this work adopts the event-driven mechanism of ExSpike and builds an inference accelerator on the PYNQ-Z2 FPGA that executes all layers of the network. It consists of AXI data reading, weight loading and decompression, event generation, parallel accumulation, neuron processing and attention processing modules, which are reused across layers.} {The 8:16 weights are streamed in compressed form and expanded on chip, so the pruning mainly reduces the weight traffic, while event-driven execution skips zero spikes.}\par{Fig.~\ref{fig1} shows one DDR front end shared by two event-driven cores, with orange blocks marking our additions. A block-wise 8:16 decompressor (a 16-bit mask plus eight INT8 weights, selected by a running-rank MUX) restores one dense 1152-bit 
\begin{table}[H]
\caption{Ablation of Ternary Spikes, Attention Scaling and Pruning}
\label{tab:ablation}
\centering
\setlength{\tabcolsep}{3pt}
\resizebox{0.9\columnwidth}{!}{%
\begin{tabular}{cccccccc}
\toprule
 & \multicolumn{4}{c}{\textbf{Ternary spikes}} & \multirow{2}{*}{\textbf{Scaling}} & \multirow{2}{*}{\textbf{Weights}} & \multirow{2}{*}{\textbf{Accuracy (\%)}} \\
\cmidrule(lr){2-5}
 & \textbf{Tokeniser} & \textbf{Q/K/V} & \textbf{Attention} & \textbf{MLP} & & & \\
\midrule
\multirow{6}{*}{\rotatebox[origin=c]{90}{\textit{Placement}}} & -- & -- & -- & -- & Fixed & Dense & 91.11 \\
 & -- & $\checkmark$ & -- & -- & Fixed & Dense & \textbf{91.36} \\
 & $\checkmark$ & -- & -- & -- & Fixed & Dense & 90.12 \\
 & -- & $\checkmark$ & $\checkmark$ & -- & Fixed & Dense & 90.10 \\
 & $\checkmark$ & -- & $\checkmark$ & $\checkmark$ & Fixed & Dense & 88.07 \\
 & $\checkmark$ & $\checkmark$ & $\checkmark$ & $\checkmark$ & Fixed & Dense & 87.89 \\
\midrule
\multirow{2}{*}{\rotatebox[origin=c]{90}{\textit{Scale}}} & -- & $\checkmark$ & -- & -- & Fixed & Dense & 91.36 \\
 & -- & $\checkmark$ & -- & -- & Learn. & Dense & \textbf{91.57} \\
\midrule
\multirow{3}{*}{\rotatebox[origin=c]{90}{\textit{Pruning}}} & -- & $\checkmark$ & -- & -- & Learn. & RIA 4:8 & 89.41 \\
 & -- & $\checkmark$ & -- & -- & Fixed & RIA 8:16 & 90.17 \\
  & -- & $\checkmark$ & -- & -- & Learn. & RIA 8:16 & \textbf{90.50} \\
\bottomrule
\end{tabular}%
}
\end{table}
weight row per cycle, so both cores see the same dense weight stream as the baseline. Core A is ExSpike-VGG11 ($P = 16$): a zero-event filter, 16 WPE lanes and a threshold-$\theta$ LIF. Core B is our ternary Spikformer: a priority-encoded dual-issue engine fetches two rows per cycle, 128 independent lanes accumulate, and the epilogue performs BN, a ternary LIF and softmax-free attention. Overall, this reduces the DDR footprint from 18.97 to 11.94~MB and the cycle count from 3.31~M to 2.52~M.}

{As shown in Fig.~\ref{fig3}, input images are processed by the Spiking Tokeniser to extract features, with intermediate spikes stored as bitmaps. The event generator skips zero values and extracts up to two valid events per cycle. RIA 8:16 compressed weights are loaded from DDR, decompressed and buffered on-chip for computation by the 128-lane parallel accumulation array. Network layers share computational resources through channel tiling, followed by batch normalisation (BN), neuron updates and residual processing.}

Ternary Attention computes $Q(K^\top V)$ through signed addition and subtraction, skips zero-valued spikes, and uses an on-chip KV buffer to avoid storing the $N\times N$ attention matrix. Subsequent MLP and classification operations.












\section{Experimental Results}\label{sec:experimental_results}
\subsection{Experimental Setup}

\begin{table*}[t!]
\caption{Comprehensive Hardware Performance Comparison of the Proposed TriSpark with Previous FPGA-Based SNN Accelerators.}
\label{tab:sota_comparison}
\centering
\setlength{\tabcolsep}{3pt}
\resizebox{\textwidth}{!}{%
\begin{tabular}{clllllcccccccccccc}
\toprule
 & \multirow{2}{*}{\textbf{Work}} & \multirow{2}{*}{\textbf{Device}} & \multirow{2}{*}{\textbf{MHz}} & \multirow{2}{*}{\textbf{Data}} & \multirow{2}{*}{\textbf{Model}} & \multirow{2}{*}{\textbf{Acc.}} & \multirow{2}{*}{\textbf{PE}} & \multirow{2}{*}{\textbf{kLUT}} & \multirow{2}{*}{\textbf{kFF}} & \multirow{2}{*}{\textbf{BRAM}} & \multirow{2}{*}{\textbf{DSP}} & \multirow{2}{*}{\textbf{FPS}} & \multirow{2}{*}{\textbf{GOPS}} & \multicolumn{3}{c}{\textbf{GOPS/W}} & \multirow{2}{*}{\textbf{Pwr.}} \\
\cmidrule(lr){15-17}
 & & & & & & & & & & & & & & total & /PE & /kLUT & \\
\midrule
\multirow{12}{*}{\rotatebox[origin=c]{90}{\textit{Convolutional SNNs}}} & Cerebron~\cite{b18} & z7100 & 200 & C10 & MobileNet & 91.90 & 256 & 85 & 70 & 283 & 0 & 90 & 44 & 31.6 & 0.12 & 0.37 & -- \\
 & Cerebron~\cite{b18} & z7100 & 200 & MLND & SegNet & 97.30 & 256 & 85 & 70 & 283 & 0 & 1250 & 45 & 32.1 & 0.13 & 0.38 & -- \\
 & DeepFire2~\cite{b19} & vu9p & 550 & C10 & VGG10 & 87.10 & -- & 125 & -- & 511 & 2025 & 23255 & 10400 & 517.9 & -- & 0.44 & -- \\
 & NEURAL~\cite{b21} & v2000t & 200 & C10 & VGG11 & 93.45 & 256 & 74 & 63 & 138 & 0 & 68 & 41 & 52.4 & 0.20 & 0.71 & -- \\
 & STISA~\cite{b22} & zu9eg & 200 & C10 & RN18 & 95.29 & 387 & 137 & 137 & 160 & 0 & 49 & 126 & 74.7 & 0.19 & 0.55 & -- \\
 & SConvNSys~\cite{b24} & u250 & 250 & C10 & VGG11 & 91.48 & 1024 & 308 & 243 & 325 & 0 & 73 & 183 & 105.3 & 0.10 & 0.34 & -- \\
 & SConvNSys~\cite{b24} & u250 & 250 & MLND & USegNet & 99.00 & 800 & 312 & 257 & 287 & 3 & 154 & 44 & 24.2 & 0.03 & 0.08 & -- \\
 & ExSpike~\cite{b4} & v2000t & 200 & C10 & VGG11 & 93.89 & 352 & 41 & 40 & 312 & 0 & 148 & 362 & 211.9 & 0.60 & 5.17 & S \\
 & ExSpike~\cite{b4} & v2000t & 200 & C10 & RN18 & 94.98 & 352 & 41 & 40 & 312 & 0 & 85 & 209 & 120.6 & 0.34 & 2.94 & S \\
 & ExSpike~\cite{b4} & v2000t & 200 & MLND & SegNet & 98.70 & 352 & 43 & 44 & 310 & 0 & 1633 & 123 & 82.8 & 0.24 & 1.93 & S \\
 & ExSpike-Z2$^\ddagger$ & z7020 & 100 & C10 & VGG11 & 93.89 & 176 & 37 & 27 & 129 & 2 & 30.7 & 75 & 139.6 & 0.79 & 3.65 & M \\
 & \textbf{TriSpark-CNN}$^\ddagger$ & \textbf{z7020} & \textbf{100} & \textbf{C10} & \textbf{VGG11} & \textbf{94.12} & \textbf{176} & \textbf{39} & \textbf{50} & \textbf{129} & \textbf{2} & \textbf{40.5} & \textbf{99} & \textbf{199.8} & \textbf{1.14} & \textbf{4.97} & \textbf{M} \\
\midrule
\multirow{6}{*}{\rotatebox[origin=c]{90}{\textit{Transformers}}} & SpikeTA~\cite{b20} & u280 & 300 & C100 & SF-2-512 & 78.40 & 35622 & 503 & -- & 1366 & 7249 & -- & 28980 & 405.6 & 0.01 & 0.10 & -- \\
 & FireFly-T~\cite{b23} & zu5ev & 300 & C10 & SF-4-256 & 94.45 & 8192 & 46 & 117 & 100 & 304 & 907 & 3029 & 696.6 & 0.08 & 3.43 & E \\
 & FireFly-T~\cite{b23} & zu5ev & 300 & C100 & SF-2-512 & 78.38 & 8192 & 46 & 117 & 100 & 304 & 630 & 3317 & 762.9 & 0.09 & 3.75 & E \\
 & ExSpike~\cite{b4} & v2000t & 200 & C10 & SF-4-256 & 94.45 & 352 & 40 & 40 & 312 & 0 & 197 & 479 & 281.9 & 0.80 & 7.05 & S \\
 & ExSpike~\cite{b4} & v2000t & 200 & C100 & SF-2-512 & 75.81 & 352 & 41 & 40 & 335 & 0 & 51 & 464 & 267.5 & 0.76 & 6.53 & S \\
 & \textbf{TriSpark}$^\ddagger$ & \textbf{z7020} & \textbf{100} & \textbf{C10} & \textbf{TSF-4-384} & \textbf{90.50} & \textbf{128} & \textbf{32} & \textbf{32} & \textbf{135} & \textbf{47} & \textbf{46.9} & \textbf{351} & \textbf{568.1} & \textbf{4.44} & \textbf{10.32} & \textbf{M} \\
\bottomrule
\end{tabular}%
}
\par\vspace{2pt}
{\scriptsize Reproduced from~\cite{b4}. $^\ddagger$Same board, measured power; VGG11 accuracy from the reference model, verified on the board. SF-$L$-$D$: SpikingFormer; TSF: ternary SpikingFormer with RIA 8:16; TriSpark-CNN: ExSpike-Z2 with RIA 8:16 weight streaming (fine-tuned weights). Pwr.: S = Vivado+SAIF, E = Vivado estimate, M = measured, -- = not stated.}
\end{table*}

To verify the accelerators designed with our proposed TriSpark, two case studies are conducted: (a) Algorithm performance and (b) FPGA hardware implementation.
Algorithm-oriented experiments investigate the effects of ternary Q/K/V spike representation, learnable attention scaling factors, and RIA N: M weight sparsity on the model.
Hardware experiments focus on evaluating the hardware performance of the accelerators designed with TriSpark.

Experiments are carried out on CIFAR-10, with 10,000 $32\times32$ test images.
TriSpark is implemented with RTL targeting the PYNQ-Z2 FPGA board at under 100 MHz, using Vivado 2022.2.
ExSpike's open-source RTL is ported to the same board as a baseline for fair comparison, and its metrics evaluation methods are adapted; the GOPS/W/kLUT includes DSP equivalents.
Model training was conducted on a host equipped with an AMD Ryzen 9 8945H processor and an 
\begin{figure}[H]
    \centering
    \includegraphics[width=0.5\textwidth]{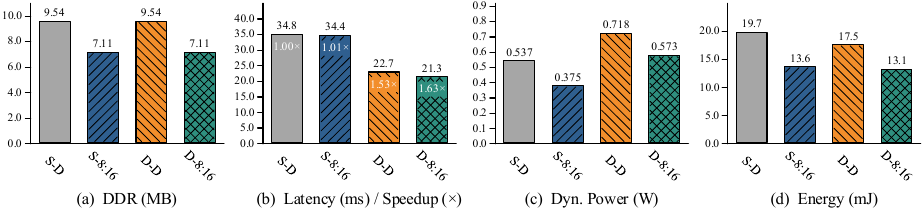} 
    \caption{DDR bandwidth, inference latency, dynamic power, and energy-per-image comparison across different configurations.}
    \label{2}
\end{figure}
NVIDIA GeForce RTX 4060 Laptop GPU.
The software environment used Python 3.10.22. 
Dynamic power is calculated as the difference between continuous inference and idle power measured using an external power meter.


\subsection{Algorithm-Level Evaluation}

To explore the applicability of ternary spikes across network modules, we conduct ablation experiments by applying ternarisation to different combinations of the Tokeniser, Q/K/V, other attention spiking neurons, and MLP in SpikingFormer.In the placement ablation of Table~\ref{tab:ablation}, ternarising only the Q/K/V branches achieves the best classification performance.Accordingly, we introduce ternary spikes only in the Q/K/V branches to construct the Ternary Spiking Self-Attention (TSSA) module, while keeping all other modules in binary spike form, and forming the basis for learnable attention scaling, RIA semi-structured pruning, and FPGA implementation.



On this basis, a trainable scaling factor is assigned to each Transformer block.
This parameter is shared by all attention heads within the block and adaptively adjusts attention output amplitudes to accommodate different layer features.
Comparative experiments are conducted on CIFAR-10 to evaluate classification performance under different attention configurations.



In the placement and scale blocks of Table~\ref{tab:ablation}, the proposed ternary Q/K/V with fixed scaling improves accuracy by 0.25 percentage points over binary SpikingFormer.
This demonstrates that ternary spikes in selected layers can improve accuracy while preserving the network architecture.



After introducing the learnable scaling factor, the model reaches 91.57\%, a 0.46\% accuracy gain, indicating that learnable scaling can further boost the ternary self-attention model's classification performance. Each Transformer block can adjust its attention response amplitude during training to adapt to the feature-distribution shift caused by ternary spikes.


On this basis, we introduce RIA-guided N:M semi-structured weight pruning to sparsify the Q/K/V projection weights in the attention module and the MLP weights in order to reduce the computational and storage overhead of the model.
We test both the dense baseline model and the pruned sparse model, and record the classification accuracy as well as the actual weight sparsity.
The pruning ablation results are listed in the pruning block of Table~\ref{tab:ablation}.

After RIA 4:8 pruning, the model accuracy drops to 89.41\%.
By contrast, RIA 8:16 pruning maintains an accuracy of 90.50\%.
Although both pruning configurations share the same target sparsity, 8:16 achieves better accuracy than the 4:8 configuration due to the selection flexibility, but also has a higher hardware execution overhead as the trade-off.


\subsection{FPGA Hardware Evaluation}\label{sec:hw_eval}
We deploy the SNNs developed with TriSpark and evaluate their performance on the FPGA at 100 MHz.
The deployed checkpoint uses RIA 8:16 masks learned during training, which reaches 90.50\% on CIFAR-10 with INT8 weights.

Fig.~\ref{2} shows that fewer weights alone do not shorten latency: the compute-bound single-issue engine turns RIA 8:16 only into energy savings. The dual-issue engine, which handles two events per cycle through the two weight-buffer ports, makes the blocks bandwidth-bound, so RIA 8:16 then also yields a speedup at the lowest energy per image. The RIA pruning thus pays off in hardware once the event engine can exploit it.S-D, S-8:16, D-D and D-8:16 denote single-issue dense, single-issue pruned, dual-issue dense and dual-issue pruned configurations, respectively.

In Table~\ref{tab:sota_comparison}, we reproduced ExSpike with their open-source code on the PYNQ-Z2 board for a fair comparation with our proposed accelerator and other SNN accelerators on FPGAs.
For Spiking CNNs, TriSpark reaches second place in the area-normalised energy efficiency, which is 1.46$\times$ and 2.8$\times$ higher than the reproduced ExSpike and original FireFly-T.
Although one of the ExSpike variants obtains a slightly better GOPS/W/kLUT, TriSpark’s advantage in accuracy compensates for this, as a trade-off.
For the Spiking transformers, the reproduction of ExSpike is infeasible because of the PYNQ-Z2 board's hardware resource limitations, but the area-normalised energy efficiency of the proposed TriSpark again dominated all other SNN variants, demonstrating the efficiency of its design.

\section{Conclusion}\label{sec:conclusion}


In this paper, we present TriSpark, a sparse ternary Spiking network design framework for FPGA-based image classification.
TriSpark introduces ternary spikes into the Q/K/V branches, combined with block-wise learnable attention scaling and RIA-guided 8:16 semi-structured pruning to exploit both
spike-level and weight-level sparsity, addressing two key limitations in deploying Spiking networks on resource-constrained edge FPGAs.
Experimental results on PYNQ-Z2 show up to 2.8$\times$ area-normalised energy efficiency of the accelerator with TriSpark compared with previous works, demonstrating its supreme efficiency benefiting from the preceding design.
Future work will explore the potential of the TriSpark on larger SNNs and FPGA platforms with more effective hardware and software co-design strategies.

\bibliographystyle{IEEEtran}
\bibliography{references.bib}

\end{document}